\documentclass[aps,pra,reprint,amsmath,amssymb,superscriptaddress,floatfix]{revtex4-2}

\usepackage{graphicx}
\usepackage{url}
\usepackage{siunitx}

\begin{document}


\title{Coupled Tunneling and Optical Modeling of Multi-Junction Laser Diodes:
The Role of Spatial Hole Burning and Tunneling Parameters}
\thanks{Published in Phys.\ Rev.\ Appl.\ \textbf{26}, 064032 (2026), December 2026,
\href{https://doi.org/10.1103/kmxd-pl3c}{DOI: 10.1103/kmxd-pl3c}.}

\author{Eduard Kuhn}
\email{Contact author: kuhn@wias-berlin.de}
\affiliation{Weierstrass Institute for Applied Analysis and Stochastics (WIAS), 10117 Berlin, Germany}

\author{Daria Dolinina}
\affiliation{Ferdinand-Braun-Institut (FBH), 12489 Berlin, Germany}

\author{Markus Kantner}
\affiliation{Weierstrass Institute for Applied Analysis and Stochastics (WIAS), 10117 Berlin, Germany}

\author{Uwe Bandelow}
\affiliation{Weierstrass Institute for Applied Analysis and Stochastics (WIAS), 10117 Berlin, Germany}

\author{Andreas Schenk}
\affiliation{Integrated Systems Laboratory, ETH Zurich, 8092 Zurich,
Switzerland}

\author{Hans Wenzel}
\affiliation{Ferdinand-Braun-Institut (FBH), 12489 Berlin, Germany}


\begin{abstract}
Multi-junction tunnel diode lasers achieve high output power by electrically
connecting multiple active regions through heavily doped tunnel junctions
operated in reverse bias.
Accurate simulation of these devices requires self-consistent treatment of
carrier transport, optical fields, and longitudinal power distribution.
However, commercial simulation tools often implement only a subset of the
necessary physical models, limiting their quantitative accuracy.
We present a simulation framework that combines a nonlocal
band-to-band tunneling formulation based on Landauer's conduction formula
with Wentzel-Kramers-Brillouin (WKB) transmission rates,
self-consistent solution of the Helmholtz equation for optical mode
calculations, and the treat-power-as-parameter approach for computing
longitudinal power profiles.
We demonstrate the model through simulations of three-junction InGaAs/GaAs
laser diodes.
The sensitivity of the operating voltage and the conversion efficiency to the
tunneling parameters and to the tunnel junction doping is investigated,
together with spatial hole burning effects across different cavity lengths.
\end{abstract}


\maketitle


\section{Introduction}

Multi-junction tunnel diode lasers have emerged as enabling technologies for
high-power applications ranging from materials processing to directed energy
systems, offering unprecedented combinations of output power, efficiency, and
wavelength versatility~\cite{multijunction1,multijunction2}.
By electrically and optically connecting multiple active regions in series
through tunnel junctions, these devices achieve power levels well beyond
those accessible to conventional single-junction designs~\cite{cascade_review,
Wenzel2021b,Wenzel2022,Ammouri2023,Crump:25}.
Key applications include industrial materials processing, automotive and
long-range LiDAR systems~\cite{applications}, defense applications, optical
pumping of solid-state lasers, and medical diagnostics, with commercial
demand driving continued advances in device performance~\cite{tunnel_review}.
This technological importance motivates the development of accurate
physics-based models to guide device optimization.

The operation of multi-junction diode lasers fundamentally depends on tunnel
junctions as the enabling components.
Operated in reverse bias, these heavily doped p-n junctions
($> \SI{e19}{\per\cubic\centi\meter}$) use quantum mechanical
band-to-band tunneling to generate charge carriers on both sides,
thereby creating a series
electrical connection between successive diodes~\cite{tunnel_review}.
However, the incorporation of tunnel junctions presents several
design constraints.
Each tunnel junction contributes a voltage drop that accumulates across the
device stack, reducing the conversion efficiency proportional to the number of
junctions.
Furthermore, the high free carrier concentration required for efficient
tunneling introduces substantial optical absorption, making it essential to
engineer the waveguide structure such that the optical mode exhibits minimal
overlap with the tunnel junction regions.
While heat generation is predominantly associated with the multiple active
regions rather than the tunnel junctions themselves, reverse-biased junctions
can provide beneficial localized Peltier cooling effects.
Despite this cooling mechanism, the total thermal load from operating
multiple active regions simultaneously presents thermal
management challenges.
To help with the optimization and design of these devices,
a simulation tool is needed that incorporates all relevant effects.

Various band-to-band tunneling (BTBT) models exist in the literature for
simulating reverse-biased tunnel junctions, with local generation models
representing the simplest approach.
These local models treat carrier generation as occurring at a single spatial
position and are often combined with empirical fitting functions to match
experimental IV characteristics.
However, local BTBT models do not properly account for the spatial separation
of electron and hole generation inherent in the quantum mechanical tunneling
process, where electrons are generated in the conduction band on one side of
the junction while holes are generated in the valence band on the opposite
side.
This approximation can produce unphysical results such as net current at
thermal equilibrium and introduce systematic errors in voltage predictions.
Nonlocal BTBT models based on Landauer's conduction formula and the
Wentzel-Kramers-Brillouin (WKB) approximation properly capture this spatial
separation and ensure thermodynamic consistency. More rigorous treatments
using non-equilibrium Green's function (NEGF) theory~\cite{Esseni2017}
remain computationally prohibitive for device-scale simulations and are
therefore typically restricted to the tunnel junction region~\cite{Gullino2024}.
Spatial hole burning—the longitudinal carrier depletion caused by power
extraction along the cavity—is frequently neglected or approximated using
oversimplified models~\cite{Wenzel2023,shb_mitigation}, despite its
significant impact on gain uniformity and efficiency in multi-junction
devices.
For accurate multi-junction device simulation, these physical effects must be
included, as their omission introduces quantitative errors that accumulate.
Another important effect at high optical output powers is two-photon
absorption~\cite{Juodawlkis08}, where the simultaneous absorption of two
photons creates a nonlinear intensity-dependent loss that can significantly
reduce efficiency and limit maximum output power in high-brightness devices.

Accurate simulation of multi-junction lasers requires self-consistent
treatment of coupled electrical and optical
physics~\cite{Steiger2008}.
This work presents a simulation framework addressing these
modeling requirements.
Carrier transport follows from drift-diffusion equations, utilizing a
nonlocal band-to-band tunneling model for the tunnel junctions derived from Landauer's
conduction formula combined with WKB transmission probability calculations,
thereby properly representing the spatial separation between electron and
hole generation sites.
The optical modes are calculated using the Helmholtz equation
which incorporates carrier-induced changes in both the refractive index and the local gain.
The treat-power-as-parameter (TPP) approach provides the longitudinal power
distribution, which enables a quantitative analysis of spatial hole burning
effects.
We apply this framework to three-junction InGaAs/GaAs laser diodes,
investigating the influence of spatial hole burning, tunneling parameter
variations (including the WKB prefactor, effective masses, and tunnel
junction doping), and two-photon absorption on device performance.


\section{Model Description}

The simulation framework couples carrier transport via drift-diffusion
equations, nonlocal band-to-band tunneling through WKB transmission
probabilities, self-consistent optical field calculations via the Helmholtz
equation, and the longitudinal power distribution obtained with the
treat-power-as-parameter method.
This section describes each component and their coupling.

\subsection{Drift-Diffusion Equations}

The charge carrier transport is described by the standard drift-diffusion
model consisting of Poisson's equation and continuity equations for electrons
and holes:
\begin{align}
-\partial_x & \left( \epsilon_{\mathrm{s}} \partial_x \psi \right) =
q\left( C + p - n\right) \label{eq:poisson}\\
\partial_x & j_n = q R(\psi, \phi_n, \phi_p) - q G_{c}(x) +q R_{\mathrm{stim}}
- q G_{\mathrm{2PA}}(x) \label{eq:cont_n}\\
\partial_x & j_p = -q R(\psi, \phi_n, \phi_p) + q G_{v}(x) -q R_{\mathrm{stim}}
+ q G_{\mathrm{2PA}}(x), \label{eq:cont_p}
\end{align}
where $\psi$ is the electrostatic potential, $\phi_n$ and $\phi_p$ are the
quasi-Fermi potentials for electrons and holes, $\epsilon_{\mathrm{s}}$ is
the static permittivity, $q$ is the elementary charge magnitude, and $C$
represents fixed charges due to doping.

The continuity equations include four physical processes:
(1) the recombination term $R(\psi, \phi_n, \phi_p)$ accounting for
Shockley-Read-Hall, radiative, and Auger recombination;
(2) the tunnel generation rates $G_{c}(x)$ and $G_v(x)$ describing spatially
separated electron and hole generation in tunnel junctions
(Section~\ref{sec:tunneling});
(3) the stimulated emission recombination rate $R_{\mathrm{stim}}$
representing carrier loss due to stimulated emission
(Section~\ref{sec:optical});
and (4) the generation rate due to two-photon absorption $G_{\mathrm{2PA}}(x)$
creating electron-hole pairs from optical field absorption
(Section~\ref{sec:optical}).

The carrier current densities are given by
 \begin{align}
j_n &= -q\mu_n n \partial_x \phi_n \label{eq:jn}\\
j_p &= -q\mu_p p \partial_x \phi_p, \label{eq:jp}
\end{align}
where $\mu_n$ and $\mu_p$ are the electron and hole mobilities.
Carrier densities follow from the quasi-Fermi potentials via Fermi-Dirac
statistics: $n = N_c\mathcal{F}_{1/2}(\eta_n)$ and
$p = N_v\mathcal{F}_{1/2}(\eta_p)$, where
$\eta_n = (q(\psi-\phi_n) - E_{c,0})/(k_{\mathrm{B}} T)$ and
$\eta_p = (q(\phi_p-\psi) + E_{v,0})/(k_{\mathrm{B}} T)$ represent the
reduced Fermi levels, with $N_c$ and $N_v$ denoting the effective densities
of states, $E_{c,0}$ and $E_{v,0}$ the band edge energies,
$k_{\mathrm{B}}$ Boltzmann's constant, $T$ the lattice temperature, and
$\mathcal{F}_{1/2}$ the Fermi-Dirac integral of order $1/2$.
The Bednarczyk approximation~\cite{Bednarczyk} for the Fermi-Dirac integral
 is used in the numerical implementation for computational efficiency.
In the quantum wells the band edge energies $E_{c,0}$ and $E_{v,0}$ are set to
the edges of the confined subbands, and the effective densities of states
$N_c$ and $N_v$ are adjusted to match the two-dimensional density of
states of those subbands, following Ref.~\cite{Wenzel_2010}.
This reproduces the carrier density integrated over a well, but not its
distribution within the well.

Each layer is treated as a separate subregion with its own material
parameters.
The subregions are coupled at the heterointerfaces by the conditions that
$\psi$, $\phi_n$ and $\phi_p$ are continuous across the interface, while the
material parameters are not.

The recombination term includes Shockley-Read-Hall (SRH), radiative, and
Auger processes:
\begin{equation}
R = \sum_{\text{process}} r_{\text{process}}(n,p) n p \left( 1 -
\exp\left(\frac{q(\phi_n-\phi_p)}{k_{\mathrm{B}} T} \right)\right),
\label{eq:recombination}
\end{equation}
where the process-specific coefficients are:
\begin{align}
r_{\mathrm{SRH}}(x;n,p) &=
\frac{1}{\tau_p(x)(n+n_{\mathrm{i}}(x))+\tau_n(x)(p+n_{\mathrm{i}}(x))}
\label{eq:rSRH}\\
r_{\mathrm{rad}}(x) &= B(x) \label{eq:rrad}\\
r_{\mathrm{Aug}}(x;n,p) &= C_n(x)n+C_p(x)p, \label{eq:raug}
\end{align}
with carrier lifetimes $\tau_{n,p}$, radiative recombination coefficient $B$,
Auger coefficients $C_{n,p}$, and intrinsic density
$n_{\mathrm{i}} = \sqrt{N_c N_v}\exp(-E_{\mathrm{G}}/(2k_{\mathrm{B}}T))$,
where $E_{\mathrm{G}}$ is the band gap energy.


\subsection{Nonlocal Band-to-Band Tunneling}
\label{sec:tunneling}

Carrier generation within tunnel junctions occurs via quantum mechanical
band-to-band tunneling processes.
Our implementation utilizes a nonlocal formulation which can be derived from Landauer's
conduction theory combined with WKB transmission
probability calculations~\cite{Kane1961,Schenk1993,CarilloNunez2015,
Esseni2017}.
An advantage of this approach is the proper treatment of spatial separation:
electrons appear in the conduction band at one classical turning point while
holes simultaneously appear in the valence band at a different location.
The generation rates for electrons in the conduction band $G_c(x)$ and holes
in the valence band $G_v(x)$ are given by:
\begin{align}
G_{c,v}(x) = &\left|\nabla E_{c,v}(x)\right|
\frac{C_{\mathrm{BTBT}}}{36\hbar} \left( f_v(E_{c,v}(x)) -
f_c(E_{c,v}(x)) \right) \nonumber \\
&\times \Lambda^{-1} \exp\left(-2\Gamma \right)
\left( 1- \exp\left(-k_m^{2}\Lambda \right) \right),
\label{eq:generation}
\end{align}
where
$\Lambda = \int_{x_c}^{x_v} dx\, \kappa^{-1}(x,E)$
and $\Gamma = \int_{x_c}^{x_v} dx\, \kappa(x,E)$
are integrals of the imaginary part of the wavevector between the classical
turning points $x_c$ and $x_v$.
These turning points are defined by
$E = E_c(x_c) = E_v(x_v)$ where the band edges are given by
\begin{equation}
E_{c,v}(x) = E_{c,v,0}(x) - q \psi(x),
\label{eq:bandedge}
\end{equation}
where $E_{c,v,0}$ are the material band edge energies and $\psi$ is the
electrostatic potential.

The imaginary part of the wavevector in the energetically forbidden region is
calculated from the two-band dispersion relation~\cite{Flietner1972}:
\begin{equation}
\kappa(x, E) = \frac{\sqrt{2m_0}}{\hbar}
\frac{\sqrt{E_{\mathrm{G}} \Delta E_c(x) \Delta E_v(x)}}
{\sqrt{m_0/m_c}\, \Delta E_v(x) + \sqrt{m_0/m_v}\, \Delta E_c(x)},
\label{eq:kappa}
\end{equation}
where $\Delta E_c(x) = E - E_c(x)$ and $\Delta E_v(x) = E_v(x) - E$, $m_c$
and $m_v$ are the effective masses in the conduction and the light-hole bands, $m_0$
is the free electron mass, $\hbar$ is the reduced Planck constant, and
$E_{\mathrm{G}}$ is the band gap.

The maximum transverse momentum $k_m$ is:
\begin{equation}
k_m^2 = \min \left( \frac{2m_c (E - E_{\mathrm{min}})}{\hbar^2},
\frac{2m_v (E_{\mathrm{max}} - E)}{\hbar^2}\right),
\label{eq:km}
\end{equation}
where $E_{\mathrm{min}}$ and $E_{\mathrm{max}}$ are the minimum conduction
band edge and maximum valence band edge in the tunneling region.

The statistical occupation factor $f_v(E) - f_c(E)$ is given by
\begin{equation}
\frac{1}{\exp{\left(\frac{E + q\phi_p(x_v)}{k_{\mathrm{B}}T}\right)} + 1}
- \frac{1}{\exp{\left(\frac{E + q\phi_n(x_c)}{k_{\mathrm{B}}T}\right)} + 1},
\label{eq:statistical}
\end{equation}
evaluated at the respective turning points using the local quasi-Fermi
potentials $\phi_n, \phi_p$. This formulation ensures zero net current at
thermal equilibrium ($\phi_n = \phi_p$), unlike local tunneling models.

In Eq.~\eqref{eq:generation} we also include an additional prefactor
$C_{\mathrm{BTBT}}$, which equals $1$ according to Ref.~\cite{Esseni2017}.
Starting instead from Ref.~\cite{CarilloNunez2015}, one obtains in the
small-field limit
\[
C_{\mathrm{BTBT}} \approx 36 \, \frac{1}{2\pi^2}
 \frac{m_c m_v}{4\hbar^4 k_{\mathrm{G}}^2}
 \left| \int_{x_c}^{x_v} dx\, M_{cv}(x) \right|^2,
\]
where $k_{\mathrm{G}}^2 = 2\mu E_{\mathrm{G}}/\hbar^2$, $\mu$ is the reduced
mass, and $M_{cv}(x)$ is the coupling between conduction and valence band
states defined in Eq.~(7) of Ref.~\cite{CarilloNunez2015}, which originates
from the interband momentum matrix element.
With
$\left| \int_{x_c}^{x_v} dx\, M_{cv}(x) \right|^2 \approx \hbar^2 E_{\mathrm{G}}/(4\mu)$
this becomes
\[
C_{\mathrm{BTBT}} \approx \frac{36}{64\pi^2} \frac{m_c m_v}{\mu^2},
\]
which for $m_c = 0.067\,m_0$ and $m_v = 0.074\,m_0$ gives
$C_{\mathrm{BTBT}} \approx 0.23$.
This estimate is obtained by replacing a Gaussian factor of width
$\ell_F = [\hbar^2 k_{\mathrm{G}}/((m_c+m_v)|\nabla E_c|)]^{1/2}$ by unity,
which requires $\ell_F$ to be large compared with the separation of the
turning points. For the junctions considered here these are approximately
\SI{1.7}{\nano\meter} and \SI{6.8}{\nano\meter}, so that the value
$C_{\mathrm{BTBT}} \approx 0.23$ should be read as an upper bound.
The two derivations therefore differ by a factor of about four, and we compare
both values in Sec.~\ref{sec:tunneling_sensitivity}.


\subsection{Optical Model and Spatial Hole Burning}
\label{sec:optical}

The vertical modes and their propagation constants inside the waveguide
are obtained using the Helmholtz equation,
which is solved self-consistently together with
the carrier transport equations.
The longitudinal power distribution is calculated using
the treat-power-as-parameter (TPP) approach~\cite{Wenzel2023}.

\subsubsection{Helmholtz Equation for Transverse Modes}

For TE polarization, the vertical mode function $\theta_\nu(x)$ and
propagation constant $\beta_\nu$ satisfy:
\begin{equation}
\frac{\partial^2}{\partial x^2}\theta_\nu(x) + k_0^2 \epsilon(x, \omega_0)
\theta_\nu(x) = \beta_\nu^2 \theta_\nu(x),
\label{eq:helmholtz}
\end{equation}
where $k_0 = \omega_0/c_0$ is the vacuum wavenumber at the reference
frequency $\omega_0$, $c_0$ is the speed of light, and $\nu$ is the mode
index.
The mode function is normalized as:
\begin{equation}
\int dx\, \left| \theta_\nu(x) \right|^2 = 1.
\label{eq:normalization}
\end{equation}
In principle, the Helmholtz equation~\eqref{eq:helmholtz} has to be solved at
every position $z$ along the cavity.
In a uniform device, the dielectric function varies only due to the variation
of the optical power density along $z$.
Therefore, the mode function and the propagation constant depend only
parametrically on the longitudinal coordinate: for a given local power density,
$\beta$ is the eigenvalue of a purely transverse problem.
This is discussed further in Sec.~\ref{sec:tpp}.

For a multi-junction laser diode with multiple active regions separated by
tunnel junctions, the waveguide structure supports multiple transverse modes.
In the following analysis, we consider a single vertical mode and omit the
mode index $\nu$ for brevity.
Lateral modes are not resolved.
The device is a broad area emitter and supports a large number of lateral modes
which share the same vertical confinement factor, and we assume that the sum of
their power densities is laterally uniform, so that the lateral direction
enters only through the device width.
In the simulations we select the mode with the largest imaginary
part of the propagation constant $\beta$, corresponding to the mode with the
highest modal gain.
For the present structure this mode has a confinement factor of
\SI{0.71}{\percent}, distributed almost equally over the three quantum wells.
Its closest competitor, the next higher order mode, has a confinement factor
\SI{16}{\percent} lower and a node in the centre of the waveguide, so that its
overlap with the central quantum well vanishes.
Since the three wells are connected in series through the tunnel junctions and
must all be pumped, this mode cannot sustain laser operation of the stack.
The same applies to the other antisymmetric modes.
The remaining modes do overlap all three wells, but their confinement factors
are lower by \SI{19}{\percent} or more, so that with the carrier density
clamped by the lasing mode their modal gain stays below the threshold value.

The complex dielectric function entering the eigenvalue problem is:
\begin{equation}
\epsilon(x, \omega_0) = \left( \tilde{n}(x) + \frac{i}{2k_0}
(g(x) - \alpha(x)) \right)^2,
\label{eq:epsilon}
\end{equation}
where $\tilde{n}$ is the refractive index, $g$ is the optical gain, and
$\alpha$ is the absorption coefficient.
Solving the Helmholtz eigenvalue problem~\eqref{eq:helmholtz} yields the
propagation constant $\beta$ (eigenvalue) and mode profile $\theta(x)$
(eigenfunction).

\subsubsection{Gain and Absorption Models}

The optical gain in the active region is modeled using the logarithmic
approximation:
\begin{equation}
g(x) = g' N_{\mathrm{tr}} \ln\left( \frac{n(x) + p(x)}{2N_{\mathrm{tr}}}
\right),
\label{eq:gain}
\end{equation}
where $g'$ is the differential gain coefficient and $N_{\mathrm{tr}}$ is the
transparency carrier density. The refractive index includes carrier-induced
changes:
\begin{equation}
\tilde{n}(x) = \tilde{n}_0(x) - \frac{\tilde{\alpha}_{\mathrm{H}} g'
N_{\mathrm{tr}}}{ k_0 } \sqrt{ \frac{n(x) + p(x)}{2 N_{\mathrm{tr}}}},
\label{eq:refractive}
\end{equation}
where $\tilde{n}_0$ is the background refractive index and
$\tilde{\alpha}_{\mathrm{H}}$ is the linewidth enhancement factor.

The absorption includes background, free carrier, and two-photon absorption
contributions:
\begin{equation}
\alpha(x) = \alpha_0(x) + f_{cn}(x) n(x) + f_{cp}(x) p(x) +
\alpha_{\mathrm{2PA}}(x),
\label{eq:absorption}
\end{equation}
where $\alpha_0$ is the background absorption, $f_{cn}, f_{cp}$ are free
carrier absorption coefficients, and the two-photon absorption term
is~\cite{Juodawlkis08}
\begin{equation}
\alpha_{\mathrm{2PA}}(x) = \mathcal{P} \beta_2(x)
\frac{\tilde{n}(x)}{n_{\mathrm{eff}}} |\theta(x)|^2,
\label{eq:tpa_absorption}
\end{equation}
with $\beta_2$ the two-photon absorption coefficient,
$n_{\mathrm{eff}} = \mathrm{Re}\, \beta/k_0$ the effective modal refractive
index, and modal power density $\mathcal{P}$ (power $P$ per device width $w$).
The background absorption $\alpha_0$ accounts for scattering at the substrate
and at material interfaces and is set to zero in the following.

\subsubsection{Stimulated Emission and TPP Method}
\label{sec:tpp}

The rate of stimulated recombination couples the optical field back to the
carrier transport equations:
\begin{equation}
R_{\mathrm{stim}} = \frac{\mathcal{P}}{c_0 \hbar \mathrm{Re}\, \beta}
\tilde{n}(x) g(x)\left| \theta(x) \right|^2.
\label{eq:R_stim}
\end{equation}

Two-photon absorption is a nonlinear process where two photons are
simultaneously absorbed to excite one electron across the band gap.
Unlike free carrier absorption which converts optical energy entirely to
heat, two-photon absorption generates electron-hole pairs similar to
stimulated emission.
The carrier generation rate due to two-photon absorption is
\begin{equation}
G_{\mathrm{2PA}}(x) = \frac{1}{2} \frac{\mathcal{P}}{c_0 \hbar \mathrm{Re}\, \beta}
\tilde{n}(x) \alpha_{\mathrm{2PA}}(x) |\theta(x)|^2,
\label{eq:tpa_generation}
\end{equation}
where the factor of 1/2 accounts for two photons being absorbed to create a
single electron-hole pair.
This generation term enters the continuity equations analogously to the
tunnel generation rates.
Two-photon absorption becomes significant at high optical power densities and
represents a fundamental limitation to power scaling in semiconductor lasers.

In the treat-power-as-parameter (TPP) method~\cite{tpp_method,
wunsche1993calculation,Wenzel2013,Wenzel2023}, modal powers are treated as
parameters. The longitudinal power distribution satisfies:
\begin{equation}
\pm \frac{\partial}{\partial z} \mathcal{P}_{\pm}(z) = 2\mathrm{Im}\,
\beta(\mathcal{P}(z), U) \mathcal{P}_{\pm}(z),
\label{eq:TPP}
\end{equation}
where $\mathcal{P}_{\pm}(z)$ are the forward and backward propagating power
densities,
$z$ is the longitudinal coordinate, $\mathcal{P}=\mathcal{P}_++\mathcal{P}_-$, and $U$
is the applied voltage. The
imaginary part of the propagation constant represents modal gain/loss. At the
facets ($z=0$ and $z=L$), reflective boundary conditions apply:
\begin{equation}
\mathcal{P}_+(0) = R_1 \mathcal{P}_-(0), \qquad \mathcal{P}_-(L) = R_2 \mathcal{P}_+(L),
\label{eq:BC}
\end{equation}
where $L$ is the cavity length and $R_1, R_2$ are facet reflectivities.

The self-consistent solution involves computing $\beta(\mathcal{P},U)$ for various
power-voltage combinations by solving the drift-diffusion and Helmholtz
equations, creating a lookup table, and then solving Eq.~(\ref{eq:TPP}) to
determine the longitudinal power profile.
The computational cost of the TPP method arises from solving the coupled
equation system multiple times at different power levels to construct the
$\beta(\mathcal{P},U)$ lookup table.
The separation into transverse and longitudinal problems relies on two facts.
First, the cavity is uniform, and its length is much larger than its transverse
dimensions, \SI{4}{\milli\meter} against a stack thickness of
\SI{8.268}{\micro\meter}.
Second, the gradients of the carrier densities and potentials along the $z$
axis are small.
At the operating point of Fig.~\ref{fig:shb_profiles} the quantum well electron
sheet density varies by \SI{15}{\percent} over the cavity, from
\SI{1.59e12}{\per\square\centi\meter} to
\SI{1.84e12}{\per\square\centi\meter}, and the hole density by
\SI{17}{\percent}, with a steepest longitudinal gradient of
\SI{5.6}{\percent\per\milli\meter} relative to the average density.
The drift-diffusion equations are therefore solved independently at each
longitudinal position, so that carrier diffusion and any other transport
between longitudinal slices is neglected.
This approach captures spatial hole burning effects arising from longitudinal
carrier density variations due to power extraction along the cavity length.



\begin{figure}[!tbp]
\centering
\includegraphics[width=\columnwidth,hiresbb]{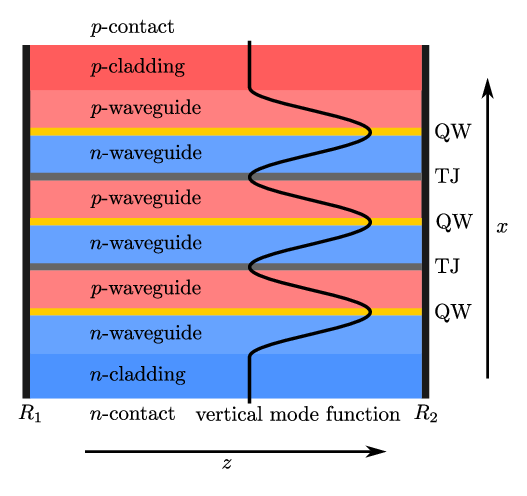}
\caption{Schematic of the multi-junction tunnel diode laser considered
in the simulations. Three active
quantum well (QW) regions are separated by two tunnel junctions (TJ), each
embedded between $p$- and $n$-waveguide layers and surrounded by
$p$- and $n$-cladding layers. The absolute square of the vertical mode function
is shown schematically as a black curve.
Facet reflectivities $R_1$ and $R_2$
define the longitudinal cavity boundaries. The transverse ($x$) and
longitudinal ($z$) directions are indicated.}
\label{fig:schematic}
\end{figure}

\subsection{Material Parameters and Numerical Solution}

Material parameters including band structure, optical properties,
recombination coefficients, and transport properties are provided in the
Appendix (Tables~\ref{tab:simulation_params} and
\ref{tab:structure_params}).

The drift-diffusion equations are solved using the Gummel method with
finite-volume discretization and modified Scharfetter-Gummel flux
schemes~\cite{Scharfetter1969} to account for Fermi-Dirac
statistics~\cite{Koprucki2015,Bessemoulin-Chatard2012,Kantner2020_SG}.
The Helmholtz equation is solved on the same grid using the finite-volume
method with Dirichlet boundary conditions at device edges.
The classical turning points entering the tunnel generation rate are located by
interpolation between grid nodes rather than being assigned to the nearest
node.
The discretized electron and hole generation rates agree analytically but not
exactly on the grid: with \num{10} points per nanometre, that is 350 points
across the junction, the imbalance between the two integrated rates stays
below \SI{0.3}{\percent} and converges at second order in the mesh spacing, so
that the total current density is constant across the junction only to within
this tolerance.
Refining the mesh in the tunnel junction by up to a factor of four changes the
junction voltage at fixed current density by less than
\SI{5}{\micro\volt}, so that the parameter sensitivities discussed in
Sec.~\ref{sec:tunneling_sensitivity} are not affected by the discretization.
The self-consistent solution procedure proceeds as follows.
First, we initialize the potentials $\psi, \phi_n, \phi_p$ and optical power
density $\mathcal{P}$, then solve the drift-diffusion equations for carrier
distributions.
Next, we calculate the dielectric function $\epsilon(x)$ from carrier
densities and solve the Helmholtz equation for the optical mode $\theta(x)$
and propagation constant $\beta$.
We then calculate the stimulated emission rate $R_{\mathrm{stim}}$, update the
potentials, and iterate until convergence.
Finally, for the longitudinal power distribution, we solve the TPP equations
using the computed $\beta(\mathcal{P},U)$ lookup table.

\section{Results}

We present simulation results for a three-junction InGaAs/GaAs tunnel diode
laser designed for emission near \SI{885}{\nano\meter}.
Figure~\ref{fig:schematic} shows a schematic of the device.
The transverse ($x$) direction runs perpendicular to the epitaxial layers,
while the longitudinal ($z$) direction is the propagation direction along the optical cavity between
the two facets with reflectivities $R_1$ and $R_2$.
First we present the device structure and vertical mode function, then
discuss the influence of longitudinal spatial hole burning, of the tunneling
parameters and of two-photon absorption.
All calculations are isothermal at \SI{300}{\kelvin}; self-heating is not
included.
The characteristics presented below therefore correspond to pulsed operation
at a duty cycle low enough that the active regions remain at the heat sink
temperature, and are not directly comparable to continuous wave measurements
at the highest currents shown.


\begin{figure}[!tbp]
\centering
\includegraphics[width=\columnwidth,hiresbb]{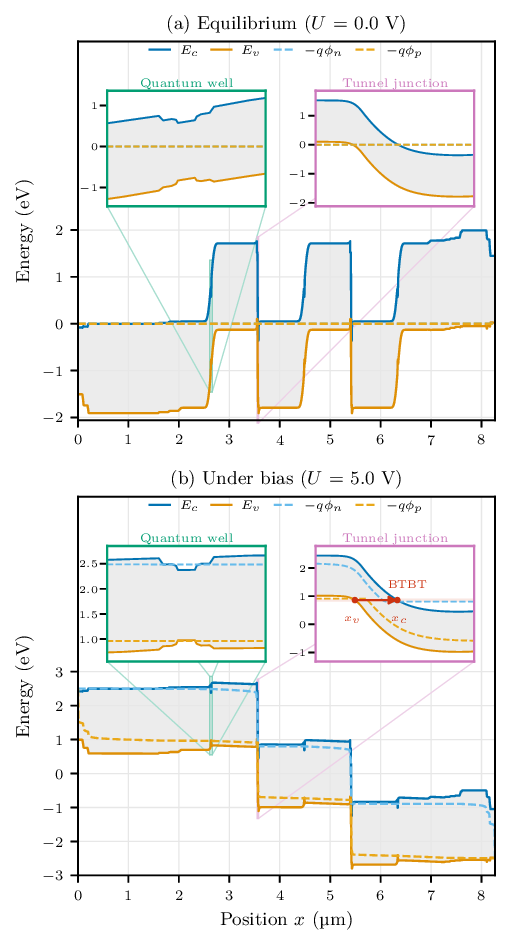}
\caption{Band diagrams of the three-junction tunnel diode laser at
(a) equilibrium ($U = \SI{0}{\volt}$) and (b) under bias
($U = \SI{5}{\volt}$), showing conduction and valence band edges ($E_c$,
$E_v$) and quasi-Fermi potentials ($-q\phi_n$, $-q\phi_p$). The three active
regions are separated by tunnel junctions visible as band discontinuities.
The insets enlarge one quantum well (green) and one tunnel junction
(purple); their positions are marked in the corresponding panel. In the
tunnel junction inset of panel (b) the shaded band marks the energy window
between the quasi-Fermi potentials and the arrow the tunneling route from the
valence band turning point $x_v$ to the conduction band turning point $x_c$;
at equilibrium the window closes and the net tunneling rate vanishes.
}
\label{fig:device_structure}
\end{figure}

\begin{figure}[!tbp]
\centering
\includegraphics[width=\columnwidth,hiresbb]{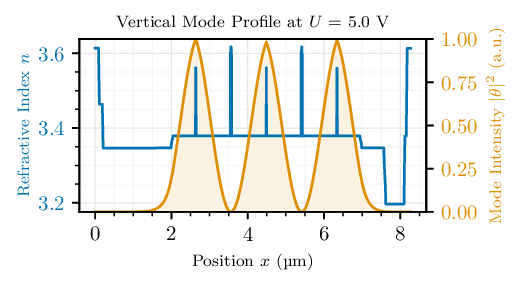}
\caption{Vertical optical mode intensity profile and real part of the
refractive index distribution at $U = \SI{5}{\volt}$. The mode is strongly
confined to the active regions with minimal overlap in tunnel junction
layers.}
\label{fig:mode_function}
\end{figure}

\subsection{Device Structure and Optical Confinement}

Figure~\ref{fig:device_structure} shows the band diagram of the simulated
three-junction device at equilibrium and under operating bias.

At equilibrium (panel a) the statistical factor in the tunnel generation rate
ensures that the quasi-Fermi potentials  ($-q\phi_n$, $-q\phi_p$) remain equal and constant
across the device.
Under a forward bias of \SI{5}{\volt} (panel b), the quasi-Fermi potentials split
significantly in the active regions, creating population inversion for laser
operation, while the tunnel junctions enable carrier transport through
band-to-band tunneling in reverse bias.
The insets enlarge one quantum well and one tunnel junction at both biases.
They illustrate the spatial separation underlying
Eq.~(\ref{eq:generation}): at the operating point the two quasi-Fermi
potentials open an energy window of about \SI{107}{\milli\electronvolt} across
the tunnel junction, and an electron at an energy inside this window traverses
about \SI{6.8}{\nano\meter} from the valence band turning point $x_v$ to the
conduction band turning point $x_c$.
The vertical optical mode profile (Fig.~\ref{fig:mode_function}) demonstrates
strong confinement in the active regions at the operating voltage of
\SI{5}{\volt}, ensuring efficient overlap with the gain regions while
minimizing interaction with heavily doped tunnel junction layers.


\begin{figure}[!tbp]
\centering
\includegraphics[width=\columnwidth,hiresbb]{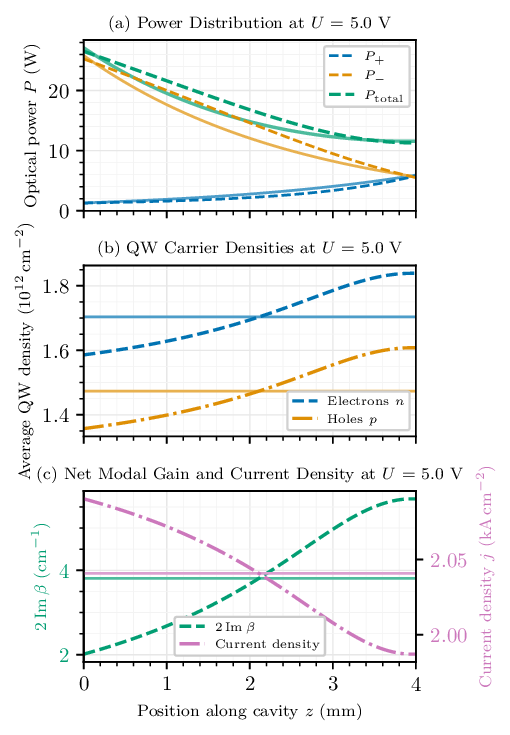}
\caption{Longitudinal profiles of (a) forward and backward propagating optical
power, (b) the electron and hole sheet densities in the quantum wells, averaged
over the three wells, and (c) the imaginary part of the propagation constant
together with the current density, showing spatial hole burning effects. The
quantity plotted in (c) is
$2\,\mathrm{Im}\,\beta$, the coefficient entering Eq.~(\ref{eq:TPP}), which is
the modal gain minus the absorption and equals the mirror loss when averaged
over the cavity at threshold. Solid lines show results without SHB (uniform
power approximation), while dashed and dash-dotted lines include SHB effects
from the self-consistent TPP solution. Carrier depletion near the high-power
output facet reduces the local gain.}
\label{fig:shb_profiles}
\end{figure}

\begin{figure}[!tbp]
\centering
\includegraphics[width=\columnwidth,hiresbb]{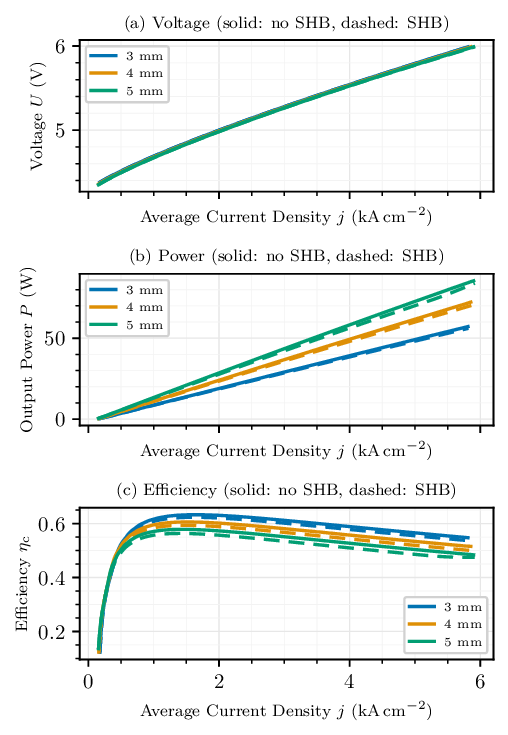}
\caption{Comparison of (a) voltage, (b) output power, and (c) efficiency
versus average current density for three cavity lengths. Solid lines: uniform
(no SHB) approximation. Dashed lines: self-consistent TPP solution including
SHB. SHB reduces the peak conversion efficiency by \num{0.97}, \num{1.24} and
\num{1.51} percentage points for cavity lengths of \SI{3}{\milli\meter},
\SI{4}{\milli\meter} and \SI{5}{\milli\meter}, respectively.}
\label{fig:shb_current_density}
\end{figure}

\subsection{Spatial Hole Burning Effects}

Longitudinal spatial hole burning (SHB) denotes
the change of the local carrier density due to the longitudinal nonuniformity
of the optical power inside the device.
The spatial distributions of the optical power, of the quantum well carrier
densities, of the optical gain and of the current density along the cavity
length are shown in Fig.~\ref{fig:shb_profiles}.
Strong carrier depletion occurs near the output facet where the optical power
density is highest, creating longitudinal nonuniformity that reduces the
local gain and increases local current density near the output facet.

Figure~\ref{fig:shb_current_density} compares voltage, output power, and
efficiency as functions of average current density for three cavity lengths
(\SI{3}{\milli\meter}, \SI{4}{\milli\meter}, \SI{5}{\milli\meter}) with and
without SHB effects included.
Using current density as the comparison variable allows reasonable comparison
between structures with different cavity lengths.
SHB reduces the front facet output power at
\SI{5}{\kilo\ampere\per\square\centi\meter} by \SI{2.0}{\percent},
\SI{2.8}{\percent} and \SI{3.6}{\percent} for cavity lengths of
\SI{3}{\milli\meter}, \SI{4}{\milli\meter} and \SI{5}{\milli\meter},
respectively.
The peak conversion efficiency $\eta_{\mathrm{c}} = P/(U I)$ of the solution
including SHB decreases with increasing cavity length,
\SI{62.3}{\percent} (\SI{3}{\milli\meter}) $\rightarrow$ \SI{59.4}{\percent}
(\SI{4}{\milli\meter}) $\rightarrow$ \SI{56.4}{\percent}
(\SI{5}{\milli\meter}); the corresponding values without SHB are
\SI{63.3}{\percent}, \SI{60.6}{\percent} and \SI{57.9}{\percent}.
This trend with the cavity length reflects the
increasing relative weight of the internal loss: the mirror loss decreases in
proportion to $1/L$, so that the internal loss, which originates entirely from
free carrier absorption because the background absorption is set to zero, takes
a growing share of the total loss.
The efficiencies quoted here are therefore an upper bound.
Repeating the \SI{4}{\milli\meter} calculation with
$\alpha_0 = \num{0.25}$, \num{0.5} and \SI{1}{\per\centi\meter} lowers the peak
conversion efficiency from \SI{59.4}{\percent} to \SI{56.1}{\percent},
\SI{53.1}{\percent} and \SI{47.9}{\percent}.
The effect of SHB 
amounts to \num{0.97}, \num{1.24} and \num{1.51}
percentage points for the three cavity lengths, so that the penalty due to SHB
grows with increasing cavity length.


\begin{figure*}[!t]
\centering
\includegraphics[width=\textwidth,hiresbb]{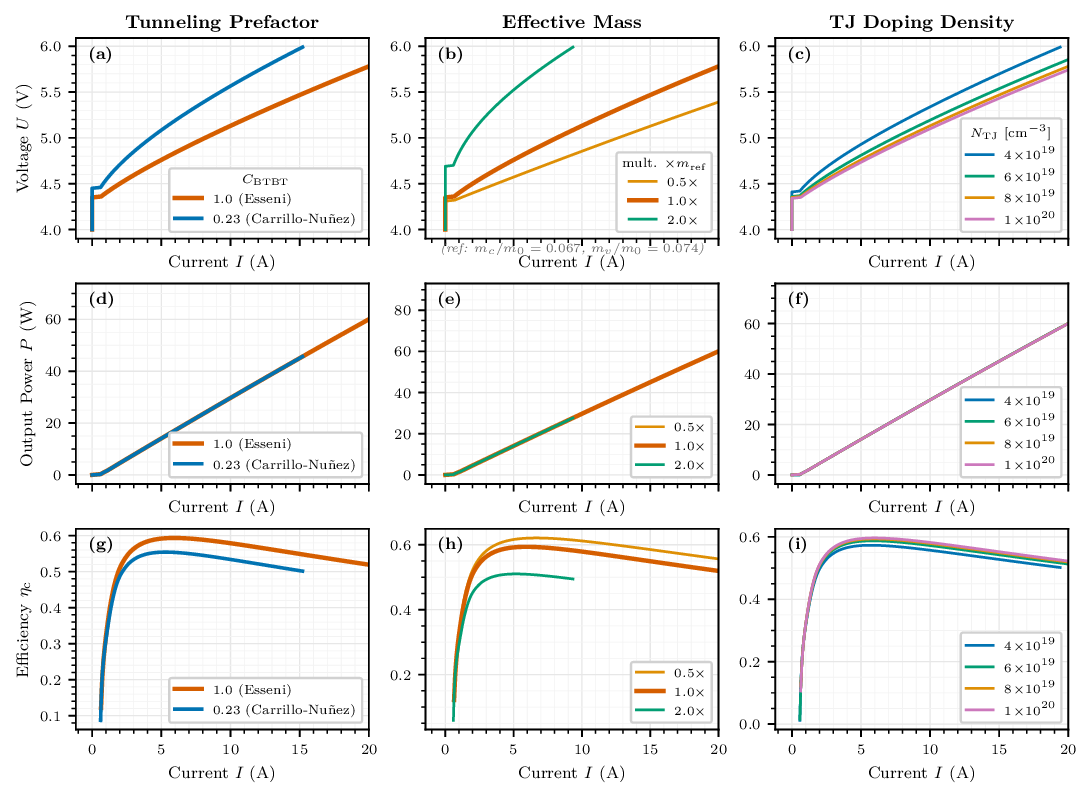}
\caption{Tunneling parameter sensitivity: effect of (left column) tunneling
prefactor $C_{\mathrm{BTBT}}$, (center column) effective mass multiplier
relative to nominal values $m_c = 0.067\,m_0$, $m_v = 0.074\,m_0$, and (right
column) tunnel junction p-doping density $N_{\mathrm{TJ}}$ (n-doping fixed)
on (a--c) current-voltage, (d--f) power-current, and (g--i) efficiency
characteristics. Nominal curves ($C_{\mathrm{BTBT}} = 1.0$, $1.0\times$
mass) are shown with thicker lines.}
\label{fig:tunneling_sensitivity}
\end{figure*}

\subsection{Tunneling Parameter Sensitivity}
\label{sec:tunneling_sensitivity}

The non-local tunneling generation rate depends on various parameters,
including the effective masses that determine the dispersion relation, the
prefactor $C_{\mathrm{BTBT}}$ that scales the theoretical WKB
transmission probability, and the tunnel junction doping densities that
control the built-in electric field and depletion width.
Figure~\ref{fig:tunneling_sensitivity} presents parametric studies for all
three key parameters simultaneously, with columns corresponding to prefactor
(left), effective mass (center), and p-doping density (right) variations,
while rows show the resulting IV, PI, and efficiency characteristics.

Figures~\ref{fig:tunneling_sensitivity}(a), (d), (g) compare the two values of
$C_{\mathrm{BTBT}}$ derived in Sec.~\ref{sec:tunneling}, namely $1$ from
Ref.~\cite{Esseni2017} and $0.23$ using the formula from Ref.~\cite{CarilloNunez2015}.
The smaller prefactor raises the operating voltage, by \SI{0.32}{\volt} at
\SI{5}{\ampere} and \SI{0.43}{\volt} at \SI{10}{\ampere}, consistent with the
additional voltage dropped across the two tunnel junctions.
Since the prefactor affects only the electrical transport, the power-current
curves (d) coincide, and the efficiency (g) therefore follows the voltage: the
peak conversion efficiency falls from \SI{59.4}{\percent} to
\SI{55.4}{\percent}, a difference of nearly four percentage points.

The effective masses $m_c$ and $m_v$ control the imaginary wavevector
magnitude in the forbidden gap and thus exponentially affect the WKB
transmission through the exponent $\Gamma$.
Figures~\ref{fig:tunneling_sensitivity}(b), (e), (h) show results for both
masses scaled together by multipliers of 0.5, 1.0 (nominal:
$m_c = 0.067\,m_0$, $m_v = 0.074\,m_0$), and 2.0.
Heavier masses reduce the tunneling transmission probability and increase
tunnel junction resistance, while lighter masses enhance tunneling.
Since the effective mass enters the generation rate in a manner similar to
the prefactor, the qualitative behavior closely resembles the prefactor
sensitivity: at \SI{5}{\ampere} the mass multiplier variation from 0.5 to 2.0
changes the operating voltage by \SI{0.95}{\volt}, and the peak conversion
efficiency spans \SI{62.1}{\percent} to \SI{51.0}{\percent}, a range of
\num{11} percentage points.
Given this sensitivity, the effective masses should be taken from reliable
band structure data rather than used as fitting parameters, and the same
applies to the tunneling prefactor.
An independent calibration of these parameters is best made against a more
rigorous transport calculation such as NEGF, or against the measured
characteristic of a complete device, since an isolated tunnel junction cannot
be contacted without series resistances comparable to its own voltage drop.

Finally, Figs.~\ref{fig:tunneling_sensitivity}(c), (f), (i) show the
influence of tunnel junction p-doping density from
\SI{4e19}{\per\cubic\centi\meter} to \SI{1.0e20}{\per\cubic\centi\meter},
while the n-doping is kept fixed.
Higher p-doping reduces tunnel junction resistance through increased field
strength and narrower depletion width, thereby lowering the operating voltage
(c).
The PI curves (f) remain nearly identical across all doping densities,
indicating that free carrier absorption has minimal impact on the output power
in this range.
Absorption by holes is included through a cross section three times larger than
the one used for electrons, which accounts for intervalence band absorption in
a linear approximation.
Its effect on the output power remains small because the overlap of the optical
mode with the tunnel junction layers is only about \num{8e-6}, three orders of
magnitude smaller than the overlap with the quantum wells, so that even a large
change of the doping there barely alters the modal absorption.
Consequently, the efficiency (i) is dominated by resistance reduction, and
maximizing p-doping within the present model yields the highest efficiency.
A more detailed treatment of intervalence band absorption than the linear
cross section used here may reveal an optimal doping density that balances
resistance against absorption losses.

\begin{figure}[!tbp]
\centering
\includegraphics[width=\columnwidth,hiresbb]{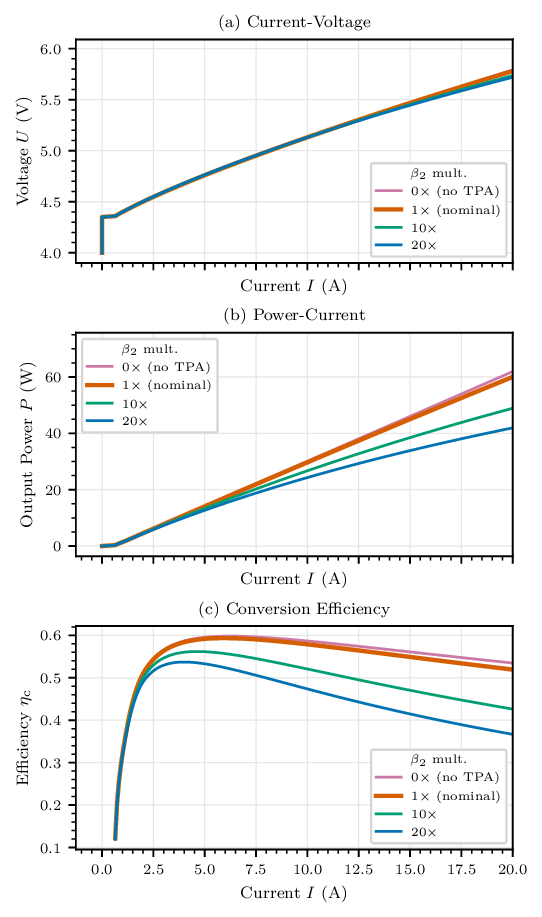}
\caption{Effect of two-photon absorption coefficient on device performance.
The $\beta_2$ array is scaled by a multiplier of $0$ (no TPA), $1\times$
(nominal), $10\times$, and $20\times$. (a) Current-voltage characteristics.
(b) Power-current characteristics. (c) Conversion efficiency. The nominal
curve is shown with a thicker line.}
\label{fig:tpa_comparison}
\end{figure}

\subsection{Two-Photon Absorption}
\label{sec:tpa}

Two-photon absorption (TPA) is a nonlinear optical loss mechanism in which
two photons are simultaneously absorbed to excite a carrier across the
bandgap.
Unlike linear free-carrier absorption, TPA losses scale with the square of
the optical intensity and therefore become increasingly significant at high
output powers.
To quantify the influence of TPA on device performance, we scale the nominal
$\beta_2$ array by multipliers ranging from $0$ (TPA disabled) to $20\times$
the nominal value.
Figure~\ref{fig:tpa_comparison} shows the resulting current-voltage (a),
power-current (b), and conversion efficiency (c) characteristics.

At low current densities, TPA has negligible effect on both the IV and PI
curves, as expected from the quadratic intensity dependence.
With TPA disabled ($\beta_2 = 0$), the power-current characteristic remains
nearly linear up to high currents.
For the nominal $\beta_2$ value, a slight downward bending of the PI curve
becomes visible at higher currents, indicating the onset of nonlinear
absorption losses.
Increasing $\beta_2$ by factors of 10 and 20 produces progressively stronger
curvature in the PI curves (b) and more pronounced roll-off in efficiency at
high currents (c).
The voltage characteristics (a) show very small differences at low currents,
with slightly lower voltages observed at higher currents for increased TPA
values, likely due to additional carriers generated by two-photon absorption
contributing to the current flow.
These results show that TPA provides an intrinsic, temperature independent
contribution to the roll-off at high power densities.
In continuous wave operation this contribution would be obscured by
self-heating, which is not included here.

\section{Conclusions}

This work has developed a computational framework for
simulating multi-junction tunnel diode lasers that incorporates nonlocal
band-to-band tunneling through Landauer's conduction formula combined with
WKB transmission probabilities, self-consistent determination of optical
fields, and spatial hole burning effects computed via the
treat-power-as-parameter approach.

Simulations of three-junction InGaAs/GaAs laser diodes demonstrate the
importance of each physical effect.
Spatial hole burning causes longitudinal carrier depletion that reduces the
peak conversion efficiency by \num{0.97}, \num{1.24} and \num{1.51} percentage
points for cavity lengths of \SI{3}{\milli\meter}, \SI{4}{\milli\meter} and
\SI{5}{\milli\meter}, so that the penalty grows with cavity length and power
level.
The background absorption is set to zero throughout, so that the absolute
efficiencies quoted here are an upper bound and the spatial hole burning
penalties a lower bound.
Parametric studies show that the tunneling prefactor, the effective masses and
the tunnel junction doping all act through the tunnel junction resistance, and
the magnitude of this sensitivity is the practically relevant result: the two
values of $C_{\mathrm{BTBT}}$ derived in the literature, $1$ and $0.23$, change
the peak conversion efficiency from \SI{59.4}{\percent} to
\SI{55.4}{\percent}, while scaling both effective masses between $0.5$ and
$2.0$ times their nominal values spans \num{11} percentage points.
These two spans are not independent: the prefactor and the masses act on the
same generation rate and can be made equivalent at a given operating point,
though not across the whole characteristic.
The prefactor and the masses should therefore be taken from reliable theory
rather than used as fitting parameters, and calibrated against a more rigorous
transport calculation such as NEGF or against the measured characteristic of a
complete device.
In pulsed operation two-photon absorption remains negligible at low current densities but becomes
increasingly important at high output powers, where the nonlinear
intensity-dependent losses produce observable curvature in the power-current
characteristics and reduced conversion efficiency.
Future work should extend the model to include thermal effects from
self-heating for the simulation in continuous wave operation. 

\begin{acknowledgments}
This work was funded by the `Bundesministerium f\"{u}r Forschung, Technologie
und Raumfahrt' (BMFTR) grant 13F1015F as part of DIOHELIOS.
M. K. acknowledges financial support from the Einstein Foundation Berlin.
\end{acknowledgments}


\appendix

\section{Simulation Parameters}

This appendix provides the complete set of parameters used in the simulations
of the three-junction InGaAs/GaAs tunnel diode laser.


\begin{table}[h]
\centering
\caption{Simulation parameters for three-junction InGaAs/GaAs tunnel diode
laser}
\label{tab:simulation_params}
\small
\begin{tabular}{lcc}
\hline
Parameter & Value & Unit \\
\hline
Temperature $T$ & 300 & \si{\kelvin} \\
Wavelength $\lambda_0$ & 885 & \si{\nano\meter} \\
Background loss $\alpha_0$ & 0 & \si{\per\meter} \\
Device width $w$ & 100 & \si{\micro\meter} \\
Front facet reflectivity $R_1$ & 0.05 & -- \\
Rear facet reflectivity $R_2$ & 0.95 & -- \\[0.5em]
Differential gain $g'$ & \num{1.42e-19} & \si{\meter\squared} \\
Transparency density $N_{\mathrm{tr}}$ & \num{2.14e24} &
\si{\per\cubic\meter} \\
Linewidth enhancement factor $\tilde{\alpha}_\mathrm{H}$ & 1.05 & -- \\[0.5em]
Electron coefficient $f_{cn}$ & \num{4.0e-22} & \si{\meter\squared} \\
Hole coefficient $f_{cp}$ & \num{1.2e-21} & \si{\meter\squared} \\[0.5em]
Conduction band effective mass $m_c$ & 0.067 & $m_0$ \\
Valence band effective mass $m_v$ & 0.074 & $m_0$ \\[0.5em]
Electron lifetime $\tau_n$ & 4.0 & \si{\nano\second} \\
Hole lifetime $\tau_p$ & 4.0 & \si{\nano\second} \\[0.5em]
$B$ coefficient & \num{1.6e-16} & \si{\cubic\meter\per\second} \\[0.5em]
$C_n$ coefficient & \num{1.0e-42} & \si{\meter\tothe{6}\per\second} \\
$C_p$ coefficient & \num{1.0e-42} & \si{\meter\tothe{6}\per\second} \\[0.5em]
\hline
\end{tabular}
\end{table}


\subsection{Device Layer Structure}

\begin{table*}[t]
\centering
\caption{Complete layer-by-layer structure of the three-junction InGaAs/GaAs
tunnel diode laser}
\label{tab:structure_params}
\small
\begin{tabular}{ccccccccccc}
\hline
Layer & $d$ & $N_{\mathrm{dop}}$ & $E_g$ & $E_c$ & $\varepsilon_r$ & $n_r$ &
$N_c$ & $N_v$ & $\mu_n / \mu_p$ & $\beta_2$ \\
 & (nm) & (\si{\per\cubic\centi\meter}) & (eV) & (eV) & & (real) &
(\si{\per\cubic\centi\meter}) & (\si{\per\cubic\centi\meter}) &
(\si{\centi\meter\squared\per\volt\per\second}) & (\si{\meter\per\watt}) \\
\hline
1 & 100 & \num{-2.0e18} & 1.425 & 0.000 & 12.85 & 3.617 & \num{4.3e17} &
\num{1.27e19} & 2286 / 148 & 0 \\
2 & 100 & \num{-2.0e18} & 1.681 & 0.156 & 12.38 & 3.466 & \num{5.8e17} &
\num{1.36e19} & 1324 / 98 & \num{1.6e-10} \\
3 & 1400 & \num{-1.0e18} & 1.905 & 0.274 & 11.89 & 3.347 & \num{1.2e18} &
\num{1.45e19} & 234 / 71 & \num{1.3e-10} \\
4 & 200 & \num{-5.0e17} & 1.905 & 0.274 & 11.89 & 3.347 & \num{1.2e18} &
\num{1.45e19} & 304 / 81 & \num{1.3e-10} \\
5 & 200 & \num{-2.0e17} & 1.905 & 0.274 & 11.89 & 3.347 & \num{1.2e18} &
\num{1.45e19} & 416 / 96 & \num{1.3e-10} \\
6 & 30 & \num{-2.0e17} & 1.869 & 0.256 & 11.97 & 3.366 & \num{8.6e17} &
\num{1.43e19} & 705 / 104 & \num{1.3e-10} \\
7 & 600 & \num{-1.0e17} & 1.845 & 0.243 & 12.02 & 3.379 & \num{7.7e17} &
\num{1.42e19} & 1191 / 123 & \num{1.4e-10} \\
8 & 5 & \num{-1.0e16} & 1.629 & 0.098 & 12.36 & 3.435 & \num{7.5e17} &
\num{1.44e19} & 2559 / 151 & \num{1.7e-10} \\
9 & 6 & \num{-1.0e16} & 1.401 & $-0.023$ & 12.96 & 3.646 & \num{1.1e18} &
\num{6.4e18} & 6224 / 345 & 0 \\
10 & 5 & \num{-1.0e16} & 1.629 & 0.098 & 12.36 & 3.435 & \num{7.5e17} &
\num{1.44e19} & 2559 / 151 & \num{1.7e-10} \\
11 & 900 & \num{1.0e17} & 1.845 & 0.243 & 12.02 & 3.379 & \num{7.7e17} &
\num{1.42e19} & 1191 / 123 & \num{1.4e-10} \\
12 & 15 & \num{8.0e19} & 1.425 & 0.000 & 12.85 & 3.617 & \num{4.3e17} &
\num{1.27e19} & 993 / 60 & 0 \\
13 & 20 & \num{-2.0e19} & 1.425 & 0.000 & 12.85 & 3.617 & \num{4.3e17} &
\num{1.27e19} & 1319 / 83 & 0 \\
14 & 900 & \num{-1.0e17} & 1.845 & 0.243 & 12.02 & 3.379 & \num{7.7e17} &
\num{1.42e19} & 1191 / 123 & \num{1.4e-10} \\
15 & 5 & \num{-1.0e16} & 1.629 & 0.098 & 12.36 & 3.435 & \num{7.5e17} &
\num{1.44e19} & 2559 / 151 & \num{1.7e-10} \\
16 & 6 & \num{-1.0e16} & 1.401 & $-0.023$ & 12.96 & 3.646 & \num{1.1e18} &
\num{6.4e18} & 6224 / 345 & 0 \\
17 & 5 & \num{-1.0e16} & 1.629 & 0.098 & 12.36 & 3.435 & \num{7.5e17} &
\num{1.44e19} & 2559 / 151 & \num{1.7e-10} \\
18 & 900 & \num{1.0e17} & 1.845 & 0.243 & 12.02 & 3.379 & \num{7.7e17} &
\num{1.42e19} & 1191 / 123 & \num{1.4e-10} \\
19 & 15 & \num{8.0e19} & 1.425 & 0.000 & 12.85 & 3.617 & \num{4.3e17} &
\num{1.27e19} & 993 / 60 & 0 \\
20 & 20 & \num{-2.0e19} & 1.425 & 0.000 & 12.85 & 3.617 & \num{4.3e17} &
\num{1.27e19} & 1319 / 83 & 0 \\
21 & 900 & \num{-1.0e17} & 1.845 & 0.243 & 12.02 & 3.379 & \num{7.7e17} &
\num{1.42e19} & 1191 / 123 & \num{1.4e-10} \\
22 & 5 & \num{-1.0e16} & 1.629 & 0.098 & 12.36 & 3.435 & \num{7.5e17} &
\num{1.44e19} & 2559 / 151 & \num{1.7e-10} \\
23 & 6 & \num{-1.0e16} & 1.401 & $-0.023$ & 12.96 & 3.646 & \num{1.1e18} &
\num{6.4e18} & 6224 / 345 & 0 \\
24 & 5 & \num{-1.0e16} & 1.629 & 0.098 & 12.36 & 3.435 & \num{7.5e17} &
\num{1.44e19} & 2559 / 151 & \num{1.7e-10} \\
25 & 200 & \num{1.0e17} & 1.845 & 0.243 & 12.02 & 3.379 & \num{7.7e17} &
\num{1.42e19} & 1191 / 123 & \num{1.4e-10} \\
26 & 400 & \num{1.0e17} & 1.845 & 0.243 & 12.02 & 3.379 & \num{7.7e17} &
\num{1.42e19} & 1191 / 123 & \num{1.4e-10} \\
27 & 30 & \num{1.0e17} & 1.869 & 0.256 & 11.97 & 3.366 & \num{8.6e17} &
\num{1.43e19} & 855 / 116 & \num{1.3e-10} \\
28 & 300 & \num{1.0e17} & 1.905 & 0.274 & 11.89 & 3.347 & \num{1.2e18} &
\num{1.45e19} & 507 / 107 & \num{1.3e-10} \\
29 & 100 & \num{2.0e17} & 1.905 & 0.274 & 11.89 & 3.347 & \num{1.2e18} &
\num{1.45e19} & 416 / 96 & \num{1.3e-10} \\
30 & 100 & \num{5.0e17} & 1.905 & 0.274 & 11.89 & 3.347 & \num{1.2e18} &
\num{1.45e19} & 304 / 81 & \num{1.3e-10} \\
31 & 100 & \num{1.0e18} & 1.905 & 0.274 & 11.89 & 3.347 & \num{1.2e18} &
\num{1.45e19} & 234 / 71 & \num{1.3e-10} \\
32 & 30 & \num{2.0e18} & 2.014 & 0.312 & 11.56 & 3.274 & \num{1.4e19} &
\num{1.51e19} & 73 / 45 & \num{1.1e-10} \\
33 & 500 & \num{2.0e18} & 2.047 & 0.269 & 11.20 & 3.197 & \num{1.4e19} &
\num{1.58e19} & 73 / 36 & \num{0.8e-10} \\
34 & 60 & \num{2.5e18} & 1.845 & 0.243 & 12.02 & 3.379 & \num{7.7e17} &
\num{1.42e19} & 412 / 66 & \num{1.4e-10} \\
35 & 100 & \num{2.0e19} & 1.425 & 0.000 & 12.85 & 3.617 & \num{4.3e17} &
\num{1.27e19} & 1319 / 83 & 0 \\
\hline
\multicolumn{11}{l}{\small Total thickness: \SI{8.268}{\micro\meter}. Active
QWs: layers 9, 16, 23 ($\beta_2=0$). Tunnel junctions: layers 12--13, 19--20
($\beta_2=0$).} \\
\multicolumn{11}{l}{\small In the column $N_{\mathrm{dop}}$ a negative sign
denotes donors ($n$-type) and a positive sign acceptors ($p$-type).} \\
\end{tabular}
\end{table*}


%


\end{document}